\documentclass[10pt,conference]{IEEEtran}

\usepackage{graphicx}
\usepackage{booktabs}
\usepackage{array}
\usepackage{xcolor}
\usepackage{fontawesome5}
\usepackage{url}  

\definecolor{iconhue}{HTML}{0072B2}

\newcommand{\icon}[1]{{\normalfont\color{iconhue}\small#1}}

\newcommand{\iFind}{\icon{\faHandPointRight}}
\DeclareUrlCommand\ghpath{\urlstyle{tt}}

\usepackage[T1]{fontenc}
\usepackage[utf8]{inputenc}
\usepackage{cite}
\usepackage{url}
\usepackage{listings}
\usepackage{enumitem}
\usepackage[varqu]{zi4}  
\usepackage{microtype}
\DisableLigatures[-]{encoding=T1,family=tt*}  
\usepackage{upquote}
\usepackage{orcidlink}
\usepackage{caption}
\usepackage{hyperref}
\definecolor{ACMBlue}{RGB}{0,85,162} 
\hypersetup{
    colorlinks=true,
    citecolor=ACMBlue,
    filecolor=black,
    linkcolor=ACMBlue,
    urlcolor=ACMBlue
    }

\definecolor{diffadd}{rgb}{0.0,0.4,0.0}
\definecolor{diffdel}{rgb}{0.6,0.0,0.0}
\definecolor{diffcom}{gray}{0.4}
\definecolor{keywordblue}{rgb}{0.13,0.13,1}
\definecolor{stringgray}{rgb}{0.4,0.4,0.4}
\definecolor{darkgreen}{RGB}{0,120,70}

\definecolor{kwc}{RGB}{20,80,175}
\definecolor{strc}{RGB}{176,86,10}
\definecolor{cmtc}{RGB}{40,120,55}
\definecolor{bgc}{RGB}{247,248,250}
\definecolor{frc}{RGB}{200,205,212}
\lstdefinelanguage{TypeScript}{
  keywords={import,from,const,let,await,async,new,function,return,export},
  sensitive=true,
  comment=[l]{//},
  morecomment=[s]{/*}{*/},
  morestring=[b]',
  morestring=[b]"
}
\usepackage{xcolor}
\usepackage{relsize}

\usepackage{pifont}
\usepackage{hyperref}

\newcommand{\correspondingauthor}{%
    \textsuperscript{%
        \href{mailto:ogenrwot@unlv.nevada.edu}{\ding{41}}}}

\newcommand{\nd}{\vspace{1mm}\noindent}

\usepackage{tikz}
\usetikzlibrary{arrows.meta,positioning,fit,backgrounds}
\newif\ifcompactpipeline
\compactpipelinetrue

\makeatletter
\renewcommand\paragraph{\@startsection{paragraph}{4}{\z@}%
  {1.1ex \@plus 0.5ex \@minus 0.2ex}{-0.6em}%
  {\normalfont\normalsize\bfseries}}
\makeatother

\renewcommand{\lstlistingname}{\bfseries Listing}
\makeatletter
\def\fnum@lstlisting{%
  \lstlistingname
  \ifx\lst@@caption\@empty\else~\thelstlisting\normalfont\fi}%
\makeatother

\def\nMinedRepos{\NA}         

\def\pctDefPinned{\NA}

\def\pctDefUnpinned{\NA}

\def\nTsApp{\NA}

\def\nTsAppLegacyOnly{\NA}

\def\pctTsAppLegacyOnly{\NA}

\def\nRespPyOnVOne{\NA}

\def\pctRespPyMoved{\NA}

\def\pctRespPyDeferred{\NA}
\def\pctRespPyDeferredCorpus{\NA}
\def\pctRespPyMovedCorpus{\NA}

\IfFileExists{numbers.tex}{

\def\nMinedRepos{32,939}

\def\nRespPyOnVOne{8,810}

\def\nTsApp{1,042}

\def\nTsAppLegacyOnly{90}

\def\pctDefPinned{32.1}

\def\pctDefUnpinned{31.0}

\def\pctRespPyDeferred{10.4}

\def\pctRespPyDeferredCorpus{1.1}

\def\pctRespPyMoved{17.8}

\def\pctRespPyMovedCorpus{1.7}

\def\pctTsAppLegacyOnly{8.6}

}{}
\graphicspath{{figures/}}

\newcommand{\rev}[1]{\texttt{#1}}

\definecolor{findingbg}{HTML}{EEF3F7}
\newcommand{\finding}[3]{%
  \par\addvspace{4pt}%
  \noindent
  \setlength{\fboxsep}{5pt}%
  \colorbox{findingbg}{%
    \begin{minipage}{\dimexpr\columnwidth-2\fboxsep\relax}%
      \small#1\hspace{0.35em}\textbf{#2}~#3%
    \end{minipage}}%
  \par\addvspace{5pt}}

\begin{document}
\bstctlcite{IEEEcontrol:no_dash}

\title{Beyond SDK Upgrades: Migration Responses and Protocol Support in the MCP Ecosystem}


\author{
\IEEEauthorblockN{
Daniel Ogenrwot~\orcidlink{0000-0002-0133-8164}\correspondingauthor,
Woojoong Kim~\orcidlink{0009-0007-8068-1035},
John Businge~\orcidlink{0000-0003-3206-7085}}
\IEEEauthorblockA{
\textit{University of Nevada, Las Vegas}\\
Las Vegas, USA\\
\{ogenrwot, kimw19\}@unlv.nevada.edu, john.businge@unlv.edu}
}

\maketitle

\begin{abstract}
The Model Context Protocol (MCP) connects applications built on large language models to external tools and data. Its \rev{2026-07-28} revision shipped with v2 of the official Python and TypeScript SDKs. We mined \nMinedRepos\ GitHub repositories for v2 adoption signals, v1 ceilings, and source-inferred protocol support. Existing TypeScript server entry points retain legacy behavior after an upgrade. Manual inspection
confirmed that at least \pctTsAppLegacyOnly\% of classifiable TypeScript
v2 servers still served only the legacy protocol. Inspected Python
ceilings were mostly reported compatibility repairs. At 30~days, the
share with v2 adoption signals among repositories that added a ceiling
was similar to that of controls matched on the renamed import and
recent activity (\pctDefPinned\% versus \pctDefUnpinned\%), higher than
that of broadly selected v1 controls, and lower than that of matched
controls after excluding same-day signals. Assessing protocol migration
requires interpreting dependency versions alongside SDK serving policies
and repository evidence.
\end{abstract}


\section{Introduction}
\label{sec:intro}

The Model Context Protocol (MCP) lets applications built on large
language models use external tools and data. For example, a coding
assistant can query an issue tracker through an MCP
server~\cite{mcprelease2026}. MCP defines how clients and servers
communicate, and MCP SDKs implement those rules. Maintainers typically
upgrade the SDK when migrating to a new protocol revision, and
dependency studies track adoption using declared
versions~\cite{decan2018}. Which protocol revision a server supports
can also depend on how the application uses the SDK. Inferring
protocol support from SDK versions alone can therefore overestimate
how many projects support the revised protocol.

The \rev{2026-07-28} MCP revision illustrates this gap. It changed
how clients and servers establish and maintain
connections~\cite{mcprelease2026} and shipped with major version~2
of the official Python and TypeScript SDKs~\cite{mcpbetasdk}.
We use v1 and v2 for SDK major versions and the date for the protocol
revision. A Python v2 server supports the new revision by
design~\cite{pysdklegacy}, whereas a TypeScript v2 server that retains
its v1-style entry point continues to support only the older
protocol~\cite{tssdksupport}. Python projects that rely on v1 can
also encounter breaking changes on a fresh install: a requirement
such as \texttt{mcp>=1.2} can resolve to incompatible v2.
The migration guide recommends adding a \emph{version ceiling}
(\texttt{mcp<2}) to stay on v1~\cite{pysdkmigration}. We call a ceiling
added before any v2 adoption signal a \emph{deferring ceiling},
based on the observed order of events.

Prior studies of Eclipse co-evolution examined how third-party plug-ins
adapted their use of internal interfaces and how those dependencies
affected compatibility across SDK
releases~\cite{businge2015eclipse,businge2012compatibility}.
We extend this line of work to MCP by mining \nMinedRepos\ GitHub
repositories to answer three research questions. A \emph{v2 adoption
signal} is a dependency declaration or import of v2. It indicates SDK
adoption, not completed migration. We call a version ceiling added
before any v2 adoption signal a \emph{deferring ceiling}.

\begin{itemize}[leftmargin=*]
    \item \textbf{RQ1a.} \textit{How did Python and TypeScript projects respond
    to the revision through v2 adoption signals and version ceilings?}
    \item \textbf{RQ1b.} \textit{After adding a deferring ceiling, how soon did
    projects show a v2 adoption signal compared with matched
    repositories with no detected ceiling?}
    \item \textbf{RQ2.} A\textit{mong projects that adopted v2, what source-level
    evidence indicates support for the new revision, and how often do
    markers of selected new features appear?}
\end{itemize}

Inspection and commit wording indicated that most reviewed Python
ceilings were compatibility repairs. At 30 days, the share of
repositories with a v2 adoption signal was similar for repositories
that added a deferring ceiling and controls matched on date, potential
exposure, and recent activity. The comparison was sensitive to control
selection and the treatment of same-day signals. Manual source
inspection confirmed that at least \pctTsAppLegacyOnly\% of
classifiable TypeScript v2 servers supported only the legacy protocol.
The replication package includes the mining pipeline, data, and
validation labels~\cite{replication}.

\section{Background}
\label{sec:background}
The \rev{2026-07-28} revision removed the initialization handshake and
protocol-level sessions, replaced resource subscriptions with a
subscription stream, and added server discovery and multi-round-trip
input, which lets a server request more information from the client
before completing a request~\cite{mcprelease2026} (Table~\ref{tab:revision}). Sampling, roots, and protocol logging were deprecated but remain available during a deprecation window. Removing mechanisms from the revision does not remove them from the SDKs: both v2 SDKs can still serve legacy clients, so an upgraded project may serve either protocol era.

\begin{table}[t]
\caption{Revision 2026-07-28: protocol changes and v2 SDK serving behavior.}
\label{tab:revision}
\centering
\begin{tabular}{@{}p{0.24\columnwidth}p{0.70\columnwidth}@{}}
\toprule
\multicolumn{2}{@{}l}{\textit{Protocol changes}} \\
Removed    & Initialization handshake; protocol-level sessions and the
             \texttt{Mcp-Session-Id} header \\
Deprecated & Sampling, roots, and protocol logging (retained during the
             deprecation window) \\
Replaced   & \texttt{resources/subscribe} with \texttt{subscriptions/listen} \\
Added      & \texttt{server/discover} for server discovery;
             \texttt{InputRequiredResult} for multi-round-trip input \\
\midrule
\multicolumn{2}{@{}l}{\textit{SDK serving behavior}} \\
Python v2     & Serves both eras by design, with no option to disable
                either~\cite{pysdklegacy} \\
TypeScript v2 & Legacy server entry points serve only the legacy era;
                \texttt{createMcpHandler} and \texttt{serveStdio} serve
                both eras by default, with an option to reject legacy
                requests~\cite{tssdksupport} \\
\bottomrule
\end{tabular}
\end{table}
 
In TypeScript, the protocol a server supports depends on its \emph{entry
point}, the SDK function or transport through which it serves MCP
requests~\cite{tssdksupport}. Listing~\ref{lst:entrypoints} shows two servers from our corpus that both declare \texttt{@modelcontextprotocol/server} v2. Server~A keeps the v1-style \texttt{StdioServerTransport} and, according to the SDK documentation, serves only the legacy protocol. Server~B uses \texttt{serveStdio} and serves both eras. We infer support from such code patterns; custom implementations can provide support by other means.

\begin{lstlisting}[language=TypeScript,
  caption={Two TypeScript v2 servers from our corpus with different
  documented protocol support (abridged).},
  label={lst:entrypoints}]
// Server A: legacy protocol only
import { StdioServerTransport }
  from '@modelcontextprotocol/server/stdio';
const transport = new StdioServerTransport();
await server.connect(transport);
 
// Server B: both protocol eras
import { serveStdio }
  from '@modelcontextprotocol/server/stdio';
serveStdio(() => createServer());
\end{lstlisting}
 
The Python v2 SDK also renamed the high-level server module from
\texttt{mcp.server.fastmcp} to \texttt{mcp.server.mcpserver}~\cite{pysdkmigration}.
A v1 project that imports the old module and declares an unbounded
requirement fails on a fresh install once the installer resolves v2. The
ceiling \texttt{mcp<2} prevents that resolution. A repository may add a
ceiling for one component while adopting v2 in another, so we measure
ceilings and adoption signals separately. Earlier revisions also broke
compatibility, for example by removing JSON-RPC batching in
\rev{2025-06-18}~\cite{mcpchangelog2025}; we focus on the transition that came with the v2
SDK releases.

\section{Study Design}
\label{sec:method}

We combined two sources: MCPCorpus~\cite{mcpcorpus}, an inventory of MCP servers and clients, and 12 GitHub searches for revision-related strings, renamed identifiers, and errors listed in the migration guide (queries in the artifact). We merged the sources on the lowercased \texttt{owner/name} of each repository, resolved each through the GitHub API, which follows renames and transfers, and kept one record per resolved repository. We excluded empty, archived, and forked repositories and those last pushed before \rev{2024-11-01}. MCP's first public specification revision is dated \rev{2024-11-05}, so this date both bounds the history we mine and excludes repositories with no activity since MCP became public. Repositories exceeding our size and mining-time limits were also excluded (limits and counts in the artifact). We mined \nMinedRepos\ repositories between \rev{2026-09-15} and \rev{2026-09-29} (the \emph{harvest}). Because the searches target revision-related terms, the corpus over-represents repositories that reacted to the revision; we therefore repeat the main analyses on the 9,684 repositories seeded from MCPCorpus alone.
 
Using PyDriller~\cite{pydriller}, we matched regular expressions against
lines added and removed on each repository's default branch, in source
files and dependency manifests (e.g., \texttt{pyproject.toml},
requirements files, and \texttt{package.json}), excluding vendored files.
We did not inspect lockfiles, and merge commits contribute no diffs.
 
RQ1a follows each repository from its state at the release
(\rev{2026-07-28 00:00 UTC}) to its harvest. RQ1b ends all observation at \rev{2026-09-15}, the first harvest day, so that every repository shares one censoring date. RQ2 classifies full application code rather than commit diffs, so we re-scanned, on \rev{2026-10-14}, the current code of the 4,577 repositories that declared v2 at harvest and remained accessible (103 were no longer accessible).

\subsection{RQ1: Responses and subsequent adoption}
 
\nd \textbf{Signals:}
A \emph{version ceiling} is a Python constraint that bounds \texttt{mcp}
below v2, such as \texttt{mcp>=1.2,<2}. A \emph{v2 adoption signal} is a
constraint that excludes v1 (e.g., \texttt{mcp>=2} or
\texttt{mcp\textasciitilde=2.0}) or an import of
\texttt{mcp.server.mcpserver}; in TypeScript, it is a declaration or
import of a v2 SDK package (patterns in the artifact). Signals indicate
SDK adoption somewhere in a repository, not that a component completed
migration. The ceiling detector ignores exact v1 pins and
compatible-release constraints on 1.x, so it undercounts v1 bounds. We do
not measure TypeScript ceilings, because npm caret ranges do not cross
major versions and the v2 SDK uses new package names.
 
\nd \textbf{Repository states:}
A repository is \emph{on v1 at the release} when its state at the release
imports the v1 SDK and declares no v2 SDK. It \emph{shows v2 adoption}
when a v2 signal is present at harvest. A post-release ceiling is
\emph{deferring} only if no v2 signal appears before or in the commit
that adds it; otherwise it may bound an older dependency alongside v2. We
reconstruct past states by reversing each commit's changes from the
counts at HEAD.
 
\nd \textbf{Detector validation, developer wording, and issues:}
We validated detectors on \emph{episodes}, runs of a repository's signal
commits separated by at most 30~days. Following work on LLM-assisted annotation~\cite{ahmed2025}, an LLM
(Claude Opus~5.5; prompts in the artifact) pre-labeled stratified samples of episodes, and two authors
checked each pre-label independently and disagreements were adjudicated under written rules (R1–R9, in the artifact). Both authors also coded a blind subset of 60 episodes without
pre-labels. A pin episode, one that adds a ceiling, was
\emph{genuine} when it adds an upper bound below 2 on the project's own \texttt{mcp} dependency that was not there before; a bound that was only moved, reformatted or re-floored, or a match on another package or on unrelated text, was not genuine. To learn why ceilings were added, both coders coded the trigger of each genuine pin episode. To characterize developer wording, we classified the subject line of each commit that introduced a pinning event (defined below) with keyword rules for repairs
(e.g., ``fix'') and temporary measures (e.g., ``for now''), and compared
the rules with manual reading of a random sample. Finally, we inspected
issues retrieved with error messages listed in the migration guide.
Wording and reported failures show what developers recorded, not their
complete intent.
 
\nd \textbf{Subsequent adoption (RQ1b):}
A \emph{pinning event} is a Python repository's first post-release
deferring ceiling, added by \rev{2026-09-15}; we call such repositories
\emph{pinned}. RQ1b includes any repository with a pinning event, not only those on v1 at the release. The outcome is the first later commit that adds a v2 adoption signal anywhere in the repository. The primary comparison includes pinned repositories that imported \texttt{mcp.server.fastmcp} immediately before the ceiling commit, which indicates potential exposure rather than a
verified failure. Each is matched on its ceiling date to five controls that, at the start of that day, imported the same module, used v1, had no detected ceiling, and showed signal activity in the preceding 90~days. Only controls must meet the activity requirement. Controls were sampled with a fixed seed, could appear in several matched sets, and remained under observation if they later added a ceiling. Both groups are followed from the matching date to \rev{2026-09-15}.
 
For each group $g$, we estimate the cumulative share of entries with a first v2 adoption signal by elapsed day~$t$, $\hat{A}_g(t)$, as one minus the Kaplan--Meier survival estimate~\cite{kaplan1958}, recording events on the matching date at $t = 0$. We report the day-30 difference $\hat{\Delta}_{30} = \hat{A}_P(30) - \hat{A}_C(30)$ between pinned~($P$) and control~($C$) entries in percentage points, with 95\% percentile intervals from 1,000 bootstrap resamples of repository identities, retaining all entries contributed by each repository in either role. The analysis assumes non-informative censoring. Sensitivity analyses vary one timing, event, sample, or control-selection choice at a time (definitions in the artifact).
 
\subsection{RQ2: Protocol support and feature markers}
 
We scanned application code at the RQ2 snapshot, excluding tests,
examples, documentation, and comments. For each repository~$r$, we label
source-inferred support for the new revision, $N_r$, and the presence of
a selected feature marker, $F_r$, as 1, 0, or unresolved, and compute
percentages over classifiable repositories.
 
A Python repository counts as a server when it imports the v2 server
module; by SDK design~\cite{pysdklegacy}, every Python v2 server has $N_r = 1$.
A TypeScript server has $N_r = 1$ when it uses \texttt{createMcpHandler} or \texttt{serveStdio}, and $N_r = 0$ when all identified entry points use v1-style transports. A repository that declares the v2 server package but exposes neither form is unresolved and excluded from the denominator.
Repositories using both SDKs form a separate group, with $N_r$ assigned from the Python SDK. $N_r = 1$ means that at least one identified endpoint supports the revision, not that every endpoint or a deployed server does.
 
Feature markers cover two capabilities: multi-round-trip input (e.g.,\texttt{InputRequiredResult}) and subscription streams (e.g., \texttt{subscriptions/listen}); the full list is in the artifact. A marker does not establish that a feature is implemented, and its absence does not establish that the feature is absent.
 
\nd \textbf{Validation:}
Validation had four steps. One author inspected the entry points of a stratified sample of 40 repositories and refined the rules. The refined classifier was then compared with manual inspection of a held-out sample of 25 repositories not used for rule development. Next, we inspected all 108 TypeScript servers initially labeled $N_r = 0$, and finally a random sample of 30 repositories labeled $F_r = 1$. Where manual inspection changed a label, reported counts use the manual label. We report Wilson score intervals for proportions, except when the observed proportion is 0 or 1, where we use the exact Clopper--Pearson interval.

\section{Results}
\label{sec:results}

\begin{table}[t]
\caption{Responses to the revision (A) and protocol support among v2
servers (B).}
\label{tab:results}
\centering
\setlength{\tabcolsep}{3.5pt}
\begin{tabular}{@{}lrrr@{}}
\toprule
\multicolumn{4}{@{}l}{\textit{A. Repositories using v1 at the release (RQ1a)}} \\
 & Python & TypeScript & \\
\midrule
Repositories                          & 8,810 & 10,519 & \\
v2 adoption signal                    & 1,572 &    731 & \\
\quad without a deferring ceiling     & 1,285 &     -- & \\
\quad with a deferring ceiling        &   287 &     -- & \\
Deferring ceiling, no v2 signal       &   631 &    n/a & \\
Neither                               & 6,607 & 9,788\textsuperscript{c} & \\
\midrule
\multicolumn{4}{@{}l}{\textit{B. v2 server repositories at re-scan (RQ2)}} \\
 & Python & TypeScript & Both SDKs \\
\midrule
Classifiable servers                  & 1,961 & 1,042 & 109 \\
Supports 2026-07-28                   & 1,961\textsuperscript{a}
                                      & 952\textsuperscript{b}
                                      & 109\textsuperscript{a} \\
Legacy-only, manually confirmed       &    -- &    90 &  -- \\
Unresolved, excluded                  &    -- &   167 &  -- \\
Selected feature marker               &   132 &   237 &  17 \\
\bottomrule
\end{tabular}
\par\smallskip
{\footnotesize\raggedright
\textsuperscript{a}Assigned from SDK design, not detected.
\textsuperscript{b}Source-inferred; positive labels validated in samples
only. \textsuperscript{c}No v2 signal; ceilings not measured.\par}
\end{table}

\subsection{RQ1: Responses to the revision and subsequent adoption}
 
\nd \textbf{Response frequencies (RQ1a):}
Most Python repositories using v1 at the release showed neither response
by harvest (Table~\ref{tab:results}-A). Of \nRespPyOnVOne\ such
repositories, \pctRespPyMoved\% showed a v2 adoption signal and
\pctRespPyDeferred\% added a deferring ceiling; 75.0\% showed neither. In TypeScript, 6.9\% of v1 repositories showed a v2 adoption signal. The corpus over-represents responding repositories: among the 3,079 Python v1 repositories seeded from MCPCorpus, only \pctRespPyMovedCorpus\% showed a v2 adoption signal and \pctRespPyDeferredCorpus\% added a deferring ceiling, so corpus-wide rates should not be read as ecosystem-wide prevalence. Ending all observation at \rev{2026-09-15} changes these rates by less than one percentage point. We validated the detectors in two rounds. In a development round, coders judged 88 of 100 sampled pin episodes genuine, and we used the errors found to refine the detection rules. On a blind subset of 60 episodes coded without pre-labels, the two
coders agreed with $\kappa = 0.88$. In a second, held-out round, 36 of 42 sampled v2 adoption signals were correct (precision 85.7\%; 95\% CI [72.2, 93.3]). Separately, reconstructed signal counts matched the Git
trees exactly for 91.0\% of 145 sampled commits; all mismatches occurred in repositories with merges. Coding instructions, rule changes, and per-round results are in the replication package.

\nd \textbf{Why ceilings were added:}
The inspected ceilings were mostly compatibility repairs. Of 37
post-release ceilings in the genuine pin episodes, 32 followed an
external report, a dependency update, or a dependency-resolution failure;
none was precautionary, and 5 gave no clear reason. Commit wording points
the same way: 50.3\% of the 1,375 subject lines that introduced a pinning
event used repair-related wording (keyword coding agreed with manual
reading for 36 of 40 subjects, $\kappa = 0.80$), and only 5 (0.4\%)
described the ceiling as temporary. Keyword matching thus misses some
repairs that manual reading identified. Issue reports describe the
failure. Of 57 inspected issues about the breaking change, most cited the
FastMCP rename and an import error, and one reported that an unbounded
\texttt{mcp>=1.0.0} requirement broke every fresh install after SDK~2.0.0
removed \texttt{mcp.server.fastmcp}. The issue categories overlap, and
the issues were retrieved with failure-related search terms, so they
describe selected reports, not prevalence (breakdown in the artifact).
 
\begin{figure}[t]
\centering
\includegraphics[width=\columnwidth,height=5.0cm,keepaspectratio]{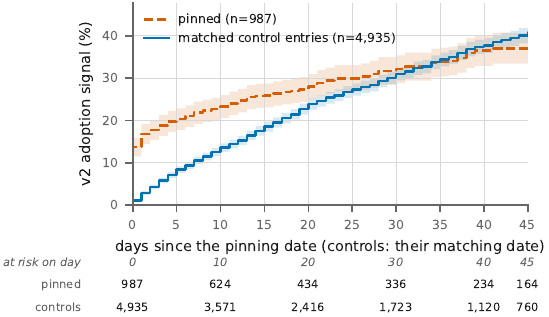}
\caption{Cumulative share with a first v2 adoption signal by days since the ceiling date (controls: matching date), with pointwise 95\% Greenwood bands.}
\label{fig:deferral}
\end{figure}

\nd \textbf{Subsequent adoption (RQ1b):}
At day~30, the estimated share with a v2 adoption signal was
\pctDefPinned\% for pinned repositories and \pctDefUnpinned\% for matched
control entries, a difference of 1.1~percentage points (95\% CI
[-2.8, 5.0]; Fig.~\ref{fig:deferral}). The primary comparison includes 987
pinned repositories that imported \texttt{mcp.server.fastmcp} (71.8\% of
1,375 pinning events) and 4,935 control entries from 1,952 distinct
repositories.
 
\begin{figure}[t]
\centering
\includegraphics[width=\columnwidth,height=5.1cm,keepaspectratio]{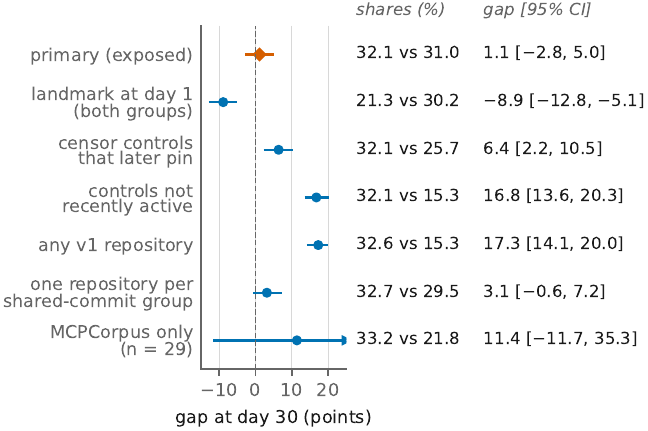}
\caption{Day-30 difference in v2 adoption signals (pinned minus control entries) under selected design variants, with 95\% repository-clustered bootstrap intervals, unadjusted for multiplicity. All variants are in the replication package.}
\label{fig:forest}
\end{figure}

Two choices change this result (Fig.~\ref{fig:forest}). The first is control selection. Without the recent-activity requirement, the gap rises to 16.8~points, and with any eligible v1 repository as a control it rises to 17.3, so the larger unadjusted association reflects recent activity as
well as exposure. Censoring controls when they add a ceiling gives a gap
of 6.4~points ([2.2, 10.5]). The second is event timing. On the ceiling
date itself, 135 pinned repositories added a v2 signal in a later commit,
which produces the early rise of the pinned curve; the control curve
catches up by day~33. When day-0 events are excluded from both groups
(a day-1 landmark), the gap among entries without a signal on the
matching day is $-8.9$~points ([$-12.8$, $-5.1$]): in this conditional
population, pinned repositories adopted more slowly. Restricting events
to \texttt{mcp.server.mcpserver} imports, removing bot-authored commits
or rewritten ceilings, and keeping one repository per shared-commit group
left the gap small. The MCPCorpus subset contains only 29 exposed pinned
repositories, and its interval includes differences in both directions.

\finding{\iFind}{Summary of RQ1.}{In the study corpus, inspected ceilings were mostly compatibility repairs. At 30~days, pinned repositories and
controls matched on the renamed import and recent activity showed similar v2 adoption-signal shares (\pctDefPinned\% vs. \pctDefUnpinned\%). This similarity holds only for the primary 30-day estimate: excluding same-day adoptions, pinned repositories adopted more slowly, and broadly selected controls produce a much larger gap in the other direction. None of these comparisons establishes equivalence or an effect of ceilings.}

\subsection{RQ2: Protocol support and feature markers}
 
A v2 dependency establishes support for the new revision only where the SDK’s serving policy provides it (Table~\ref{tab:results}-B).
 
\nd \textbf{TypeScript:}
Of \nTsApp\ classifiable TypeScript v2 servers, \nTsAppLegacyOnly\
(\pctTsAppLegacyOnly\%) were manually confirmed to serve only the legacy
protocol, and 952 (91.4\%) were source-inferred to support the new
revision. The confirmed cases come from inspecting all 108 servers
initially labeled as lacking support: 90 were legacy-only, 17 had no
in-scope v2 server and were excluded, and 1 supported the revision
through a custom implementation. Positive labels were checked only in
samples. All 11 positive calls in the held-out sample were correct, and
the classifier agreed with manual inspection on 61 of 68 judgments from
the 25 held-out repositories, each of which contributed several
judgments (breakdown in the artifact). The confirmed count is therefore a
lower bound. If the precision of positive labels were as low as the lower
limit of its 95\% interval (71.5\%), the legacy-only share would be
34.7\% (derivation in the artifact). Unresolved servers add separate
uncertainty: treating the 167 servers without a classifiable entry point
as all or none legacy-only gives 21.3\% and 7.4\%. In the MCPCorpus
subset, 88.2\% of 51 classifiable servers supported the revision (95\% CI
[76.6, 94.5]).
 
Developers often described these upgrades as migrations. In a sample of
30 confirmed legacy-only servers, 15 introduced v2 in commits that
described a migration, upgrade, or SDK replacement, and 7 named the
revision. One commit described itself as migrating the server to the v2
TypeScript SDK, yet the server kept a legacy entry point. Such messages
show how developers described the SDK change; they do not show that the
served protocol changed.
 
\nd \textbf{Python:}
For all 1,961 Python v2 servers, support for the new revision follows
from SDK design and is therefore assigned rather than detected. A v2
dependency does not always indicate a server: of 2,792 repositories that
declared or imported Python v2, 831 did not import the server module and
may include clients.
 
\nd \textbf{Feature markers}
Selected feature markers appeared in 6.7\% of Python servers, 22.7\% of
TypeScript servers, and 15.6\% of repositories using both SDKs. Manual
inspection found an implemented feature in 17 of 30 sampled
marker-positive repositories (95\% CI [39.2, 72.6]), so a marker alone is
weak evidence of implementation.

\finding{\iFind}{Summary of RQ2.}{For Python v2 servers, support for the new
revision follows from SDK design. A TypeScript v2 dependency does not
establish the same support: manual inspection confirmed that at least
\pctTsAppLegacyOnly\% of classifiable TypeScript v2 servers still served
only the legacy protocol. In neither SDK does adopting v2 establish
implementation of the revision's new features.}

\section{Discussion}

Our RQ1a results suggest that a version ceiling does not indicate a
migration status. In the cases we inspected and in developer reports,
ceilings followed installation failures after unbounded Python
requirements resolved to v2. Repair and deferral can coexist, and a
ceiling in one manifest says nothing about another component that adopts
v2. A ceiling alone therefore establishes neither inactivity, an
intention to migrate later, nor completed migration elsewhere in the
repository. As in studies of Eclipse plug-in compatibility and interface adaptation~\cite{businge2012survival,businge2015eclipse},
examining downstream code helps clarify how projects respond to
SDK changes. The failure mode also depends on package
conventions, since npm caret ranges do not cross major
versions~\cite{decan2021semver}. Earlier deprecation warnings or clearer
import errors might help maintainers diagnose such failures; this study
does not evaluate them.

For RQ1b, the association between ceilings and later v2 adoption signals
depends on how controls are selected and how same-day events are
treated. The small primary difference concerns the 30-day estimate, not
equivalent adoption over time: the curves cross, and the day-1 landmark,
which excludes matching-day signals from both groups, shows slower
adoption among the pinned repositories that remained. 
The larger association against broadly selected controls
diminished when controls were restricted by the affected
import and recent signal activity.
Matching on potential exposure and recent activity
reduces some differences between groups but not all, and none of these
comparisons estimates a causal effect of ceilings. Studies of adoption
after breaking changes should therefore report how exposure and activity
enter their comparison groups.

Finally, RQ2 shows that SDK adoption, protocol support, and feature
implementation are distinct outcomes. The serving policies of these two
SDKs, not the languages, determine what a v2 upgrade establishes.
A Python v2 server supports the revision by design, whereas
TypeScript v2 support depends on how the server is served, through specific SDK entry points or a custom implementation.
Manual source inspection confirmed that at least
\pctTsAppLegacyOnly\% of classifiable TypeScript v2 servers
in our study population remained legacy-only.
Feature markers were less common, and a marker did not always indicate
an implemented feature. Migration studies should therefore measure
these three outcomes separately rather than infer the latter two
from dependency versions. In practice, our results support checking
server entry points after a TypeScript upgrade. As a possible
improvement that we did not evaluate, the SDK could warn when
a v2 application serves only through a legacy transport.

\section{Threats to Validity}
\label{sec:threats}

Repository-level signals capture declared SDK adoption and selected
v1 ceilings. They cannot establish installed versions or migration
completion, and adoption may occur in a different component.
Excluding exact v1 pins and compatible-release ranges undercounts
ceilings. Protocol support and feature markers are inferred from source
and SDK documentation~\cite{mcpzoo}. We inspected all initially negative
TypeScript support labels and sampled positives and feature markers.
Recall for legacy-only servers remains unknown, and LLM pre-labels may
have anchored reviewers~\cite{schroeder2025}. Omitting merge-only
changes may distort historical states, and unobserved lockfiles or pins
may prevent breakage despite an affected import. Residual confounding
may persist because clustered bootstrapping accounts for repeated
repository contributions. Controls may later add ceilings, follow-up
is short, and censoring is assumed non-informative. Revision-related
searches favor responding projects, limiting ecosystem-wide inference.
The MCPCorpus-only comparison includes few eligible pinned repositories,
and duplicate-code checks address code overlap. RQ2 excludes
post-harvest adopters, and findings cover two SDKs early in the
deprecation window.

\section{Related Work}
\label{sec:related}

Prior work examines how clients migrate between
libraries~\cite{he2021javamigration} and respond to breaking dependency
updates~\cite{venturini2023}. In Eclipse, studies tracked third-party
plug-in evolution and survival~\cite{businge2012survival}
and examined compatibility across SDK
releases~\cite{businge2012compatibility}. Other studies investigated why
developers use internal interfaces and how they adapt their
code~\cite{businge2013developer,businge2015eclipse}, and how stable those interfaces are~\cite{businge2019stability}. Dependency studies examine ecosystem connectivity
~\cite{ogenrwot2026maven}, technical lag, and version
constraints~\cite{decan2018,decan2021semver,dietrich2019}.

MCP studies inventory servers~\cite{mcpcorpus,mcpzoo,barrak2026},
examine their security and maintainability~\cite{hasan2025}, and
classify faults~\cite{faulttaxonomy}. Drawing on one such inventory,
we trace how repositories responded to a breaking revision, distinguish
deferring ceilings from bounds retained alongside v2, and examine which
protocol revisions servers support after adopting v2.

\section{Conclusion and Future Work}
\label{sec:conclusion}
We studied how GitHub projects responded to the \rev{2026-07-28} MCP revision, using v2 adoption signals, version ceilings, and
source-inferred protocol support in \nMinedRepos\ repositories. In
TypeScript, an SDK upgrade did not guarantee protocol support: manual inspection confirmed that at least \pctTsAppLegacyOnly\% of classifiable v2 servers still served only the legacy protocol. In Python, inspected ceilings were mostly compatibility repairs, and whether pinned repositories later adopted v2 sooner depended on how comparison repositories were selected and how same-day adoptions were treated. Migration studies should therefore measure SDK adoption, protocol support, and feature implementation separately and account for each SDK's serving policy. We will revisit these repositories after the deprecation window
to examine subsequent SDK adoption, ceiling removal, and changes
in protocol support. We also plan runtime protocol checks and
component-level tracking to distinguish repository-wide adoption
signals from migration of the affected server.

\section*{Acknowledgment}
This research was supported by the National Science Foundation under Grant No.~2542438.

\label{sec:endofcontent}


\bibliographystyle{IEEEtran}
\bibliography{refs}

\end{document}